\documentclass[12pt]{article}

\usepackage[totalheight = 23.5cm, totalwidth = 17.8cm]{geometry}
\usepackage{amssymb,amsmath,amsfonts,amsbsy,graphicx,bm}

\usepackage{color,cancel,ulem, hyperref}

\newcommand{\dis}[1]{\begin{equation}\begin{split}#1\end{split}\end{equation}}

\begin{document}

\begin{titlepage}

\begin{center}

 {\setlength{\baselineskip}%
{1.5\baselineskip}
{\LARGE \bf 
 Scale separation as a stability condition under a positive vacuum energy
}
\par}

\vskip 1.0cm

{\large
Min-Seok Seo$^{a}$ 
\footnote[0]{e-mail : minseokseo57@gmail.com}
}

\vskip 0.5cm

{\it
$^{a}$Department of Physics Education, Korea National University of Education,
\\ 
Cheongju 28173, Republic of Korea
}

\vskip 1.2cm

\end{center}

\begin{abstract}
 
In string model where a modulus slowly rolls down a positive potential,  scale separation between the tower mass scale and the IR cutoff (Hubble parameter) provides a  stability condition of the background.
This arises from the fact that both the tower mass scale and the IR cutoff  vary with   the modulus, thus time.
If the tower mass scale decreases faster than the IR cutoff as the modulus increases in time,   scale separation will eventually break  down, indicating that the background is unstable.
In this case, the lifetime of the unstable background is enhanced compared to the prediction of the trans-Planckian censorship conjecture by a factor of $1/\sqrt{\epsilon_H}$, where $\epsilon_H$ is a slow-roll parameter. 
We also note that the AdS distance conjecture applies to the stable background with respect to  scale separation, and the instability condition is more or less consistent with that used to support the dS swampland conjecture, which combines the distance conjecture with the covariant entropy bound.

\end{abstract}

\end{titlepage}

\newpage

\section{Introduction}

 In string model building, compactifications to  anti-de Sitter (AdS) vacua often suffer from the scale separation problem, where the Kaluza-Klein (KK) mass scale is comparable to the IR cutoff, i.e., the AdS scale  \cite{Maldacena:2000mw, Gautason:2015tig} (for a review, see, e.g., \cite{Coudarchet:2023mfs}).
 This issue is evident in the perturbative regime thus may be understood in the context of the distance conjecture: as a modulus takes an increasingly large value near the boundary of moduli space (corresponding to the perturbative regime), a tower of states  becomes exponentially light, invalidating the effective field theory (EFT) \cite{Ooguri:2006in}. 
 The emergent string conjecture further predicts that a tower in this case is either a KK tower or a string tower \cite{Lee:2019xtm, Lee:2019wij}.
 Such a connection between the scale separation problem and  the distance conjecture motivates the  AdS distance conjecture, which proposed the relation $m_t \sim |V|^\alpha$ with    a positive  $\alpha$  smaller than $1/2$ \cite{Lust:2019zwm}.
 Here, $m_t$ is the tower mass scale and $V$ is the modulus potential which is negative at the AdS vacuum.
 Since the IR cutoff $H$ in $d$-dimensions is given by $|V|=[(d-1)(d-2)/(2\kappa_d^2)]H^2$ ($\kappa_d^2=8\pi G$) when the kinetic energy of the modulus is negligible, this relates $m_t$ to $H$.

 Meanwhile, regardless of the sign of the potential, both $|V|$ and $m_t$ are expected to decrease exponentially as the modulus grows extremely large in the perturbative regime.
 This suggests that  the AdS distance conjecture can be extended to the case of a positive potential where the modulus is not stabilized but rolls down slowly, such that the energy density is dominated by   the potential.
 Here the slowly varying Hubble parameter $H$ defined by the potential well approximates the   IR cutoff.
 Furthermore, it has been observed that   scale separation can be achieved more easily  when the background is not stabilized but evolves in time   \cite{Andriot:2025cyi, Bedroya:2025ris} (see also \cite{Bedroya:2025ltj}).
 These motivate an investigation of the scale separation condition in  the Friedmann-Lema\^itre-Robertson-Walker (FLRW) universe whose energy density is dominated by the positive  potential along which the modulus slowly moves.
 Such a  background  includes quasi-de Sitter (dS) space and that realized by the quintessence model, which describe an accelerating universe.
  In this case,    scale separation can be connected to the  stability condition of the background.
  More concretely, even though $m_t$ is initially higher than the IR cutoff $H$,  scale separation eventually breaks down   when $m_t$ decreases faster than $H$ in  the modulus, or equivalently, time.
  Then the EFT description of the background is no longer valid, indicating that the background must be deformed thus can be interpreted as unstable.
  
 While such a connection between   scale separation and the background stability has been pointed out in \cite{Bedroya:2025ris, Seo:2026pdx} (See also \cite{Hebecker:2023qke, Casas:2024oak}), in this article, we further explore it, to determine the lifetime of the unstable background and elucidate additional links to  cosmological predictions of string theory.
 Indeed, one immediately finds that the AdS distance conjecture applies to the stable background with respect to  scale separation \cite{Seo:2026pdx}. 
  Moreover, the distance conjecture, combined with the covariant entropy bound \cite{Bousso:1999xy}, predicts that accelerating backgrounds are generally unstable \cite{Ooguri:2018wrx}.
 This has been used to claim that dS space is unstable \cite{Danielsson:2018ztv, Obied:2018sgi} (see also  \cite{Andriot:2018wzk, Garg:2018reu, Cicoli:2018kdo, Andriot:2018mav}), and allows one to estimate  the lifetime of the unstable accelerating background.
Compared to the  prediction of the trans-Planckian censorship conjecture \cite{Bedroya:2019snp}, which argues that the accelerating phase must end before the trans-Planckian modes are stretched beyond the horizon, the resulting lifetime is enhanced by a factor of $1/\sqrt{\epsilon_H}$ where $\epsilon_H=-\dot{H}/H^2$ is a slow-roll parameter \cite{Seo:2019wsh, Cai:2019dzj, Cribiori:2025oek, Seo:2026pdx}.  
 As we will see, the lifetime of the unstable background with respect to  scale separation   is more or less consistent with this enhanced one.
  
  This article is organized as follows.
  We begin our discussion by summarizing the features of the distance conjecture and the FLRW universe driven by the modulus potential in  Section \ref{Subsec:distance} and  \ref{Subsec:cosmo}, respectively.
  In Section \ref{Sec:insta}, we examine   scale separation as a  stability condition for $V>0$, and discuss its consequences, including the lifetime of the unstable background and connections to other cosmological predictions of string theory   sketched above.
  Then we conclude.

 \section{Distance conjecture and potential dominated FLRW universe }
 \label{Sec:Rev}
 
 \subsection{Distance conjecture}
 \label{Subsec:distance}
 
  The distance conjecture   is well described by the species scale $\Lambda_{\rm sp}$, a cutoff scale above which gravity becomes strong, and the species number $N_{\rm sp}$, the number of particle species below $\Lambda_{\rm sp}$ \cite{Veneziano:2001ah, Dvali:2007hz, Dvali:2007wp}.
 In the presence of $n$ towers with tower mass scale $m_t$, they are given by  
 \dis{\Lambda_{\rm sp}=\frac{M_{{\rm Pl},d}}{N_{\rm sp}^{\frac{1}{d-2}}},\quad\quad N_{\rm sp}=\Big(\frac{\Lambda_{\rm sp}}{m_t}\Big)^n,}
 respectively, or equivalently,
 \dis{\Lambda_{\rm sp}=\Big(\frac{m_t}{M_{{\rm Pl},d}}\Big)^{\frac{n}{d+n-2}}M_{{\rm Pl},d},\quad\quad N_{\rm sp}=\Big(\frac{M_{{\rm Pl},d}}{m_t}\Big)^{\frac{n(d-2)}{d+n-2}},\label{eq:spSN}}
 explicitly showing that an increase in $N_{\rm sp}$ and a corresponding decrease in $\Lambda_{\rm sp}$ takes place as $m_t$ decreases.

For the KK tower, the KK mass scale $m_t=m_{\rm KK}$ is controlled by a volume modulus $u(x)$.
In the presence of $d$ noncompact dimensions (with coordinates $x^\mu$) and $n$ compact   dimensions (with coordinates $y^m$),  the metric ansatz for the dimensional reduction is given by
\dis{ds^2=e^{-\frac{2n}{d-2}u(x)} g_{\mu\nu}dx^\mu dx^\nu +e^{2 u(x)}g_{mn}dy^m dy^n,}
where a Weyl factor multiplying $g_{\mu\nu}$ accounts for the transformation from the Jordan to the Einstein frame.
Then the canonically normalized volume modulus is written as
\footnote{We note that $d>2$ is implicitly assumed throughout discussions.}
\dis{\rho(x)=\frac{1}{\kappa_d}\sqrt{\frac{n(d+n-2)}{d-2}}u(x),}
with $\kappa_d^2=8\pi G_d=M_{{\rm pl},d}^{-(d-2)}$, such that the KK mass scale becomes
\dis{m_{\rm KK}=e^{-\frac{d+n-2}{d-2}u }M_{{\rm Pl},d}=e^{-\sqrt{\frac{d+n-2}{n(d-2)}}\kappa_d \rho }M_{{\rm Pl},d}.}
From this, one obtains
 \dis{\Lambda_{\rm sp}=e^{-\sqrt{\frac{n}{(d-2)(d+n-2)}}\kappa_d \rho}M_{{\rm Pl},d},\quad\quad N_{\rm sp}=e^{\sqrt{\frac{n(d-2)}{d+n-2}}\kappa_d\rho},}
 respectively.
 
 Meanwhile, the string mass scale $M_s$ is related to the dilaton $\phi(x)$ by the relation
 \dis{\kappa_d^2=\frac{e^{2\phi}}{4\pi M_s^{d-2}},}
which can be rewritten as
 \dis{M_s=\frac{M_{{\rm Pl},d}}{(4\pi)^{\frac{1}{d-2}}} e^{-\kappa_d\frac{1}{\sqrt{d-2}}D},}
in terms of the canonically normalized dilaton field
 \dis{D(x)=-\frac{1}{\kappa_d}\frac{2}{\sqrt{d-2}}\phi(x).}
 Moreover, since the degeneracy of string excitations with mass $m_n=\sqrt{n}M_s$ ($n\in \mathbb{Z}^{0+}$) grows exponentially as $d_n\sim e^{\sqrt{n}}$ \cite{Kani:1989im}, $\Lambda_{\rm sp}$ and $N_{\rm sp}$ for the string tower correspond to the $n\to \infty$ limit of \eqref{eq:spSN} \cite{Castellano:2021mmx}, giving
 \dis{\Lambda_{\rm sp}=M_s =\frac{M_{{\rm Pl},d}}{(4\pi)^{\frac{1}{d-2}}} e^{-\kappa_d\frac{1}{\sqrt{d-2}}D},\quad\quad N_{\rm sp}=\Big(\frac{M_{{\rm Pl},d}}{M_s}\Big)^{d-2}=4\pi e^{ \kappa_d \sqrt{d-2}D}.}

For both KK and string towers, the decrease rate of $m_t$ with respect to the canonically normalized modulus $\varphi$ ($\rho$ for the KK tower and $D$ for the string tower) is given by
\dis{-\frac{\nabla_\varphi m_t}{\kappa_d m_t} = \sqrt{\frac{d-2+n}{n(d-2)}} \equiv \frac{\lambda_{\cal R}}{2},\label{eq:mtrate}}
where $n$ is the number of compact dimensions for the KK tower,
\footnote{In fact, $\lambda_{\cal R}$ for the KK tower is identified with the decay  rate of the potential term constructed from the Ricci scalar of the internal manifold given by $e^{-\lambda_{\cal R}\kappa_d \rho}{\cal R}_n$.}
 while the string tower corresponds to the limit $n\to \infty$, i.e., $\lambda_{\cal R}/2=1/\sqrt{d-2}$.
Furthermore, the relation
\dis{\frac{\nabla_\varphi N_{\rm sp}}{\kappa_d N_{\rm sp}}=-(d-2)\frac{\nabla_\varphi \Lambda_{\rm sp}}{\kappa_d \Lambda_{\rm sp}} =-\frac{4}{\lambda_{\cal R}^2} \frac{\nabla_\varphi m_t}{\kappa_d m_t} =\frac{2}{\lambda_{\cal R}}=\Big| \frac{\nabla_\varphi m_t}{\kappa_d m_t} \Big|^{-1} \label{eq:mtetc}}
is satisfied, from which one finds  the identity \cite{Castellano:2023stg, Castellano:2023jjt}
 \dis{\frac{\nabla_\varphi m_t}{\kappa_d m_t} \frac{\nabla_\varphi \Lambda_{\rm sp}}{\kappa_d \Lambda_{\rm sp}} =\frac{1}{d-2}.\label{eq:CRV}}

 \subsection{Potential dominated FLRW universe}
 \label{Subsec:cosmo}
 
  We now consider the $d$-dimensional homogeneous and isotropic background  realized by the scalar-gravity system.
  The metric in this case is given by the FLRW metric  $ds^2=-dt^2+a(t)^2 dx^idx^i$, and $\varphi(t)$ as well as $H(t)=\dot{a}/a$ (where dot denotes the derivative with respect to $t$) depends only on $t$, solving equations of motion
\dis{&\frac{(d-1)(d-2)}{2\kappa_d^2}H^2=\frac12 \dot{\varphi}^2 +V(\varphi),
\\
&\dot{H}=-\frac{\kappa_d^2}{d-2}\dot{\varphi}^2,
\\
&\ddot{\varphi}+(d-1)H\dot{\varphi}+\nabla_\varphi V(\varphi) =0.} 
 When the background admits an event horizon of radius $1/H$, one can introduce a horizon entropy obeying the area law,
 \dis{S_{\rm hor}=\frac{A}{4G}=\frac14 \frac{8\pi}{\kappa_d^2}
\frac{2\pi^{\frac{d-1}{2}}}{\Gamma(\frac{d-1}{2})}\frac{1}{H^{d-2}},}
and $H$ is interpreted as an IR cutoff.
 While the simplest example of such a background   is quasi-dS space where $H$ is nearly constant, it can be also realized in the quintessence model.
 More concretely, when the potential is given by
 \dis{V(\varphi)=V_0 e^{-\lambda\kappa_d\varphi },}
 an attractor solution \cite{Rudelius:2022gbz, Bedroya:2022tbh}
 \dis{\kappa_d\varphi(t)=\frac{2}{\lambda}\log\Big[\sqrt{\frac{\kappa_d^2\lambda^2 V_0}{2(\frac{4}{\lambda^2}\frac{d-1}{d-2}-1)}}t\Big],\quad\quad a(t)=a_0\Big(\frac{t}{t_0}\Big)^{\frac{4}{(d-2)\lambda^2}}\label{eq:quintsol}}
 admits an event horizon provided $\lambda <2/\sqrt{d-2}$, such that an exponent of $t$ in $a(t)$ is larger than $1$.
 \footnote{While the quintessence model allows another attractor solution,
 \dis{\kappa_d\varphi=\sqrt{\frac{d-2}{d-1}}\log\Big(\frac{t}{t_0}\Big),\quad\quad a(t)=a_0\Big(\frac{t}{t_0}\Big)^{\frac{1}{d-1}},\nonumber}
 it does not admit an event horizon as the exponent of $t$ in $a(t)$ given by $1/(d-1)$  is always smaller than $1$ for $d>2$.
 Furthermore, from
 \dis{\Big|\frac{\nabla_\varphi m_t}{\kappa_d m_t}\Big| \leq \sqrt{\frac{d-1}{d-2}}=\Big|\frac{\nabla_\varphi H}{\kappa_d H}\Big|, \nonumber}
 one finds that if $m_t >H$ initially, it is satisfied forever.
 In fact, this attractor solution corresponds to kinetic energy domination, which does not realize cosmic acceleration.}
 
 The variation of $H$ with respect to $t$ (hence $\varphi$) is typically parametrized by a slow-roll parameter
 \dis{\epsilon_H=-\frac{\dot{H}}{H^2}=\frac{1}{d-2} \frac{\kappa_d^2\dot{\varphi}^2}{H^2},\label{eq:epsilon}}
 which can be compared with a potential slow-roll parameter
 \dis{\epsilon_V=\frac{d-2}{4 }\Big(\frac{\nabla_\varphi V }{\kappa_dV}\Big)^2.\label{eq:epV}}
  For quasi-dS space, $\epsilon_H$ is approximated by $\epsilon_V$ under the slow-roll approximation $\ddot{\varphi}\ll H\dot{\varphi}$. 
 Meanwhile, in the quintessence model, $\epsilon_H=\epsilon_V$ is satisfied as an exact identity:
 \dis{\epsilon_H=\epsilon_V=\frac{d-2}{4}\lambda^2.\label{eq:epquint}}
 In both cases, the relations
 \dis{-\frac{\nabla_\varphi H}{\kappa_d H}=-\frac12\frac{\nabla_\varphi V}{\kappa_d V}=\sqrt{\frac{\epsilon_H}{d-2}},\quad\quad \frac{\nabla_\varphi S_{\rm hor}}{\kappa_d S_{\rm hor}}=-(d-2)\frac{\nabla_\varphi H}{\kappa_d H} \label{eq:Hrate}}
 holds.
 In particular, for the quintessence model, they are given by
 \dis{-\frac{\nabla_\varphi H}{\kappa_d H}=\frac{\lambda}{2},\quad\quad \frac{\nabla_\varphi S_{\rm hor}}{\kappa_d S_{\rm hor}}=\frac{d-2}{2}\lambda,\label{eq:qHrate}}
 respectively.
  
  \section{Scale separation as a stability condition}
  \label{Sec:insta}
  
 In this section, we interpret   scale separation in the evolving background with $V>0$ as a stability condition.
 This arises from the string theory prediction that both $H$ and $m_t$ are determined by some modulus $\varphi$, thus $t$, as observed in Section \ref{Sec:Rev}. 
 When $\varphi$ slowly rolls down the potential, its value increases in $t$.
 Now, if $m_t$ decreases faster than $H$ with respect to  $\varphi$, i.e.,
 \dis{\Big|\frac{\nabla_\varphi m_t}{\kappa_d m_t}\Big| > \Big|\frac{\nabla_\varphi H}{\kappa_d H}\Big|,\label{eq:inst}}
  even though $m_t>H$ (that is, two scales $m_t$ and $H$ are separated) initially, $m_t$ will eventually reach $H$ for a sufficiently large value of $\varphi$.
Then   scale separation no longer holds, leading to the breakdown of the EFT.
This can be avoided provided the background is deformed, indicating that such a background can be considered unstable.
From \eqref{eq:mtrate} and \eqref{eq:Hrate}, this instability condition reads
\dis{\frac{\lambda_{\cal R}}{2}= \sqrt{\frac{d-2+n}{n(d-2)}} > \sqrt{\frac{\epsilon_H}{d-2}},}
or equivalently, $\epsilon_H <(d-2+n)/n(\leq d-1)$: for the string tower corresponding to the $n \to \infty$ limit, it becomes $\epsilon_H<1$.
This shows that quasi-dS space where $\epsilon_H<1$ is unstable.
For the quintessence model, since $\epsilon_H$ is given by \eqref{eq:epquint} (see also \eqref{eq:qHrate}), the instability condition is written as $\lambda<\lambda_{\cal R}$.

As pointed out in \cite{Seo:2026pdx}, in the case of the quintessence model, the instability condition given by  \eqref{eq:inst}  can be related to the AdS distance conjecture \cite{Lust:2019zwm}, which suggests the scaling behavior $m_t \sim |V|^\alpha$ for a positive $\alpha$.
Indeed,   from the relation $V\sim H^2$  as well as \eqref{eq:mtrate} and \eqref{eq:qHrate}, one finds that $\alpha=\lambda_{\cal R}/(2\lambda)$.
Therefore, if the background is unstable with respect to   scale separation, i.e., $\lambda< \lambda_{\cal R}$, the inequality $\alpha > 1/2$ is satisfied, exactly opposite to the prediction of the AdS distance conjecture $\alpha \leq 1/2$.
In other words, the AdS distance conjecture bound on $\alpha$ applies to the stable quintessence model background.
We note that while the bound $\alpha\leq 1/2$ in the original AdS distance conjecture for $V>0$ comes from the Higuchi bound \cite{Higuchi:1986py}, the bound on the mass of a particle with spin $2$ or higher in dS space,
\footnote{In the case of $V<0$, the upper bound $\alpha=1/2$ corresponds to the supersymmetric AdS vacuum.  } 
  our result provides  the same bound in the quintessence model, where both $m_t$ and $V$ scale   exponentially with $\varphi$.
 In the case of   quasi-dS space, $V$ in general is not given by an exponential function of $\varphi$, but since $V$ is nearly proportional to $H^2$ and $\epsilon_H\simeq \epsilon_V$ where $\epsilon_V$ is given by \eqref{eq:epV}, one can say the AdS distance conjecture bound is violated provided 
 \dis{\alpha \equiv \Big|\frac{\nabla_\varphi m_t}{\kappa_d m_t}\Big| \Big/\Big|\frac{\nabla_\varphi V }{\kappa_dV}\Big|>\frac12  .}
 This is identical to the condition \eqref{eq:inst} that the background is unstable    with respect to  scale separation, which is satisfied in both quasi-dS space and the quintessence model.
 The discussion so far also implies that the background violating the AdS distance conjecture bound need not be forbidden: it can arise as an initial condition, but it is unstable with respect to scale separation, thus exists only for a finite time interval.

Furthermore, while $\lambda_{\cal R}\geq 2/\sqrt{d-2}$, the quintessence model background admits an event horizon provided the exponent of $t$ in $a(t)$ given by $4/[(d-2)\lambda^2]$ is larger than $1$, i.e., $\lambda < 2/\sqrt{d-2}$.
This means that such a background  is unstable with respect to scale separation as $\lambda<\lambda_{\cal R}$.
For the KK tower where $n$ is finite such that $\lambda_{\cal R}$ does not saturate the bound $2/\sqrt{d-2}$, there exists a background with $2/\sqrt{d-2} <\lambda <\lambda_{\cal R}$, hence does not admit an event horizon but unstable.
Meanwhile, for the string tower corresponding to the $n\to \infty$ limit, $\lambda_{\cal R}=2/\sqrt{d-2}$ is satisfied, then the instability condition with respect to   scale separation coincides with the condition that the background admits an event horizon.
 We   note that using \eqref{eq:mtetc} and \eqref{eq:Hrate}, the instability condition \eqref{eq:inst} also can be written as
 \dis{\Big|\frac{\nabla_\varphi V}{\kappa_d V}\Big|  \Big|\frac{\nabla_\varphi \Lambda_{\rm sp}}{\kappa_d \Lambda_{\rm sp}}\Big|<\frac{2}{d-2},}
which is  the same form as   the `asymptotic no-scale-separation condition' of \cite{Bedroya:2025ltj}.
While \cite{Bedroya:2025ltj} considered families of AdS vacua, our relation applies to the background with positive vacuum energy  and describes how $m_t$ and $H$ varies as $\varphi$ evolves in time.
Indeed, the fact that the asymptotic no-scale-separation condition can be extended to the quintessence model has been pointed out in \cite{Bedroya:2025ris}.

 Meanwhile, since $\varphi$ depends on $t$, one can estimate the `lifetime' of the unstable background  as a time scale   for $m_t ={\rm exp}[-(\lambda_{\cal R}/2)\kappa_d\varphi]M_{{\rm Pl}, d}$ to reach $H$.
 For quasi-dS space, the relation $m_t =H$ gives the variation of $\varphi$ until the breakdown of the EFT,
\dis{\kappa_d\varphi=\frac{2}{\lambda_{\cal R}} \log\Big(\frac{M_{{\rm Pl}, d}}{H}\Big).\label{eq:dSphi}} 
 While $\varphi$ in this case depends on $t$ in a nontrivial way, one can consider the `linear roll limit', where $\epsilon_H$ is very tiny and almost constant \cite{Creminelli:2008es}.
This  can be understood as follows: in the decoupling limit of gravity $\kappa_d \to 0$, $\epsilon_H \sim (\kappa_d^2\dot{\varphi}^2)/H^2$ (see \eqref{eq:epsilon}) approaches zero, thus $H$ is nearly constant, but $\epsilon_H S_{\rm hor}\sim \dot{\varphi}^2/H^d$ which is independent of $\kappa_d$ can be sizeable (for a recent discussion, see, e.g., \cite{Seo:2026kxs}). 
 Then an approximately constant $\epsilon_H S_{\rm hor}$ hence $\dot{\varphi} $  corresponds to the linear roll limit.
\footnote{ In this limit,
 \dis{\nabla_\varphi V \simeq -\frac{(d-1)(d-2)}{\kappa_d} \sqrt{\frac{\epsilon_H}{d-2}}H^2 \nonumber} 
 is also nearly constant. }
 Then $\varphi$ can be approximated by $\dot{\varphi} t$ with $\dot{\varphi} $ nearly constant, from which one obtains
 \dis{t \simeq \frac{2}{ \lambda_{\cal R} \kappa_d\dot{\varphi}} \log\Big(\frac{M_{{\rm Pl}, d}}{H}\Big) = \frac{2}{\sqrt{(d-2)\epsilon_H}\lambda_{\cal R}}\frac{1}{H} \log\Big(\frac{M_{{\rm Pl}, d}}{H}\Big),\label{eq:dSt}}
 or roughly, $t\sim [1/\sqrt{\epsilon_H}H] \log[M_{{\rm Pl}, d}/H]$.
This is enhanced from the prediction of  the trans-Planckian censorship conjecture \cite{Bedroya:2019snp} by a factor of $1/\sqrt{\epsilon_H}$ \cite{Seo:2019wsh, Cai:2019dzj}. 
 
  For the quintessence model, the condition $m_t =H$ with $H$ given by (see \eqref{eq:quintsol})
  \dis{H=\frac{4}{(d-2)\lambda^2}\frac{1}{t}=\frac{4}{(d-2)}\sqrt{\frac{\kappa_d^2  V_0}{2\lambda^2(\frac{4}{\lambda^2}\frac{d-1}{d-2}-1)}} e^{-\frac{\lambda}{2}\kappa_d\varphi}\label{eq:Hquint}}
  leads to
  \dis{\kappa_d\varphi =\frac{2}{\lambda_{\cal R}-\lambda}\log\Big[\frac{(d-2)\lambda }{4\kappa_d^{\frac{d}{d-2}}} \sqrt{\frac{2 (\frac{4}{\lambda^2}\frac{d-1}{d-2}-1)}{  V_0}}  \Big],}
  which is positive for $\lambda<\lambda_{\cal R}$, i.e., the unstable background.
  For $\lambda \ll 1$, the fiducial Hubble parameter $H_0$ defined by
  \dis{V_0=\frac{(d-1)(d-2)}{2\kappa_d^2}H_0^2} 
well approximates the nearly constant Hubble parameter during the acceleration, then one obtains $\kappa_d\varphi =(2/\lambda_{\cal R})\log[M_{{\rm Pl}, d}/H_0]+{\cal O}(\lambda)$, which coincides with $\varphi$ for  the quasi-dS space case given by \eqref{eq:dSphi}.
Furthermore, from  \eqref{eq:quintsol}, the lifetime is given by
\dis{t&=\kappa_d^{\frac{2}{d-2}}\Big(\frac{(d-2)\lambda^2}{4}\Big)^{\frac{\lambda}{\lambda_{\cal R}-\lambda}} \Big[\sqrt{\frac{2 (\frac{4}{\lambda^2}\frac{d-1}{d-2}-1)}{\lambda^2\kappa_d^{\frac{2d}{d-2}}V_0}}\Big]^{\frac{\lambda_{\cal R}}{\lambda_{\cal R}-\lambda}}
\\
&=\frac{4}{(d-2)\lambda^2}\frac{1}{H_0} +\frac{4}{(d-2)\lambda_{\cal R}\lambda}\frac{1}{H_0} \log\Big(\frac{M_{{\rm Pl}, d}}{H_0}\Big)+{\cal O}(\lambda^0)
\\
&=\frac{1}{\epsilon_H H_0}+\frac{2}{\sqrt{(d-2)\epsilon_H}\lambda_{\cal R}}\frac{1}{H_0} \log\Big(\frac{M_{{\rm Pl}, d}}{H_0}\Big)+{\cal O}(\epsilon_H^0),\label{eq:lifetime}}
where the relation $\epsilon_H=[(d-2)/4]\lambda^2$ is used for the last equality. 
 The second term in the last equality exactly coincides with the lifetime of quasi-dS space given by \eqref{eq:dSt}.
 To understand the first term, we note that in the attractor solution   \eqref{eq:quintsol},   $t=0$  corresponds to the moment of the Big Bang ($a=0$), yielding  $\varphi(t)\to-\infty$ and $H \to \infty$.
  Then for $H$ to reach $H_0$ where $\varphi=0$, it takes $t=4/[(d-2)\lambda^2](1/H_0)$ (see \eqref{eq:Hquint}), which is nothing more than  the first term.
\footnote{  We  note that when not only $\epsilon_H$ but also $\epsilon_H S_{\rm hor}$ is very tiny, namely, $\epsilon_H \ll (H/M_{{\rm Pl},d})^{d-2}$, the first term dominates the second term. 
This condition means that the smallness of $\epsilon_H$ originates from the smallness of $\dot{\varphi}^2/H^d$ as well as that of $\kappa_d^2 H^{d-2}$.
Then large fluctuations of superhorizon modes are allowed, resulting in eternal inflation \cite{Arkani-Hamed:2007ryv}.}
 Therefore, one concludes that the lifetime of the  nearly constant $H$ phase is given by the second term.

    Since the behaviors of $m_t$ and $H$ with respect to $\varphi$ are correlated with  those of $N_{\rm sp}$ and $S_{\rm hor}$, respectively, the instability condition \eqref{eq:inst} implies another instability condition,
 \dis{ \frac{\nabla_\varphi N_{\rm sp}}{\kappa_d N_{\rm sp}} >  \frac{\nabla_\varphi S_{\rm hor}}{\kappa_d S_{\rm hor}}, \label{eq:Linsta2}}
or equivalently, $\sqrt{\epsilon_H}<[2/(\sqrt{d-2}\lambda_{\cal R})]$ (see \eqref{eq:mtetc} and \eqref{eq:Hrate}).
On one hand, this can be rewritten as
\dis{\frac{4}{(d-2)\lambda_{\cal R}^2}\Big|\frac{\nabla_\varphi m_t}{\kappa_d m_t}\Big| =\frac{n}{d-2+n}\Big|\frac{\nabla_\varphi m_t}{\kappa_d m_t}\Big| > \Big|\frac{\nabla_\varphi H}{\kappa_d H}\Big|,\label{eq:cond1}}
which is equivalent to \eqref{eq:inst} up to an ${\cal O}(1)$ factor (in particular, identical to \eqref{eq:inst} for the string tower corresponding to the $n\to \infty$ limit).
On the other hand, the equality \eqref{eq:CRV} indicates that \eqref{eq:Linsta2} also can be rewritten as
\dis{\Big|\frac{\nabla_\varphi S_{\rm hor}}{\kappa_d S_{\rm hor}}\Big|\Big|\frac{\nabla_\varphi m_t}{\kappa_d m_t}\Big|=(d-2)\Big|\frac{\nabla_\varphi H}{\kappa_d H}\Big|\Big|\frac{\nabla_\varphi m_t}{\kappa_d m_t}\Big| <1.\label{eq:cond2}}
This means that the background in which $|\nabla_\varphi m_t/(\kappa_d m_t)|$ and $|\nabla_\varphi H/(\kappa_d H)|$ satisfy either \eqref{eq:cond1} or \eqref{eq:cond2} is unstable in the sense of \eqref{eq:Linsta2}. 

 Meanwhile, the area law $N_{\rm sp} \sim \Lambda_{\rm sp}^{-(d-2)}$, together with the fact that $\Lambda_{\rm sp}$ is a quantum gravity UV cutoff, indicates that   $N_{\rm sp}$ can be regarded as the entropy of the smallest black hole constructed within the framework of the EFT \cite{Cribiori:2023ffn, Basile:2023blg, Basile:2024dqq, Herraez:2024kux, Herraez:2025clp}.
  Since the black hole is formed by the matter fluctuations, \eqref{eq:Linsta2} may be interpreted that the background is unstable if it does not accommodate sufficient information contributed by the matter fluctuations.
  This quantifies the thermodynamic argument supporting the dS swampland conjecture, which combines the distance conjecture with the covariant entropy bound \cite{Ooguri:2018wrx}.  
 As observed   in \cite{Seo:2026kxs},  in the case of the quintessence model satisfying \eqref{eq:Linsta2}, the variation of $\varphi$ until $N_{\rm sp}=S_{\rm hor}$ is given by
 \dis{\kappa_d\varphi = \frac{\lambda_{\cal R}}{2}\frac{1}{1-\frac{d-2}{4}\lambda \lambda_{\cal R}}\Big[\log\Big(\frac{1}{\kappa_d^2 H_0^{d-2}}\Big)+\log\Big(\frac{4\pi^{\frac{d+1}{2}}}{ \Gamma\big(\frac{d-1}{2}\big)}\Big[\frac{\lambda}{2}\sqrt{\frac{d-2}{d-1}\Big(\frac{4}{\lambda^2}\frac{d-1}{d-2}-1\Big)}\Big]^{d-2}\Big)\Big],}
 leading to the lifetime
 \dis{t&=\frac{2}{\lambda H_0}\sqrt{\frac{\big(\frac{4}{\lambda^2}\frac{d-1}{d-2}-1\big)}{(d-1)(d-2)}} \Big[\frac{1}{\kappa_d^2 H_0^{d-2}}\frac{4\pi^{\frac{d+1}{2}}}{ \Gamma\big(\frac{d-1}{2}\big)}\Big(1-\frac{\lambda^2}{4}\frac{d-2}{d-1}\Big)\Big]^{\frac{\lambda\lambda_{\cal R}}{4}\frac{1}{1-\frac{d-2}{4}\lambda\lambda_{\cal R}}}
 \\
 &=\frac{4}{(d-2)\lambda^2}\frac{1}{H_0} +\frac{\lambda_{\cal R}}{(d-2)\lambda}\frac{1}{H_0} \log\Big(\frac{M_{{\rm Pl}, d}}{H_0}\frac{4\pi^{\frac{d+1}{2}}}{ \Gamma\big(\frac{d-1}{2}\big)}\Big)+{\cal O}(\lambda^0)
 \\
 &=\frac{1}{\epsilon_H}\frac{1}{H_0} +\frac{\lambda_{\cal R}}{2 \sqrt{(d-2)\epsilon_H}}\frac{1}{H_0} \log\Big(\frac{1}{\kappa_d^2 H_0^{d-2}} \frac{4\pi^{\frac{d+1}{2}}}{ \Gamma\big(\frac{d-1}{2}\big)}\Big)+{\cal O}(\epsilon_H^0),\label{eq:tNS}}
which is the same form as \eqref{eq:lifetime}, i.e., $t\sim (1/H)[(1/\epsilon_H)+(1/\sqrt{\epsilon_H})]$.
For quasi-dS space where $H$  is  nearly constant,
 \dis{\kappa_d\varphi=\frac{\lambda_{\cal R}}{2} \log\Big(\frac{1}{\kappa_d^2 H^{d-2}} \frac{4\pi^{\frac{d+1}{2}}}{ \Gamma\big(\frac{d-1}{2}\big)}\Big) }
is obtained, and in the linear roll limit, the lifetime is given by
\dis{t=\frac{\lambda_{\cal R}}{2 \sqrt{(d-2)\epsilon_H}}\frac{1}{H} \log\Big(\frac{1}{\kappa_d^2 H^{d-2}} \frac{4\pi^{\frac{d+1}{2}}}{ \Gamma\big(\frac{d-1}{2}\big)}\Big),}
which coincides with the second term of \eqref{eq:tNS}.
Then the interpretation is the same as the lifetime predicted by the instability condition with respect to   scale separation.

 \section{Conclusions}
 
 In this article, we point out that for the evolving background where the modulus slowly rolls down the positive potential,   scale separation can provide a stability condition.
 More concretely, if the decrease rate of the tower mass scale $m_t$ with respect to the modulus is larger than that of the IR cutoff $H$, even though $m_t>H$ initially,   scale separation breaks down.
 Then the EFT for the background is invalidated, indicating that such the background is unstable.
The lifetime of the unstable background is enhanced compared to the prediction of the trans-Planckian censorship conjecture by a factor of $1/\sqrt{\epsilon_H}$ (up to an addition of time that takes for $H$ to reach the nearly constant value). 
 We also  discuss the connection to other cosmological predictions of string theory.
 First, the AdS distance conjecture which proposed the relation $m_t\sim |V|^\alpha$ with $\alpha<1/2$ applies to the stable background with respect to  scale separation.
 Second, the instability condition with respect to   scale separation is more or less consistent with that used to support the dS swampland conjecture, which combines the distance conjecture with the covariant entropy bound.


%



\renewcommand{\theequation}{\Alph{section}.\arabic{equation}}


\end{document}